\documentclass[aps,pre,reprint,superscriptaddress,longbibliography,amsmath,amssymb]{revtex4-2}
\usepackage[T1]{fontenc}
\usepackage{lmodern}
\usepackage{graphicx}
\usepackage{bm}
\usepackage{booktabs}
\usepackage{microtype}
\usepackage{hyperref}
\hypersetup{colorlinks=true,citecolor=blue,linkcolor=blue,urlcolor=blue}
\hypersetup{pdftitle={Pointwise cooling along optimal states of an internally heated layered conductor},pdfauthor={Riyad Hassaine}}
\begin{document}
\title{Pointwise cooling along optimal states of an internally heated layered conductor}
\author{Riyad Hassaine}
\email{rhassai@purdue.edu}
\affiliation{Department of Physics and Astronomy, Purdue University,
West Lafayette, Indiana 47907, USA}
\begin{abstract}
Increasing internal heating can lower the temperature at every interior
point of a heated layer when exterior cooling is reoptimized at each
heat input. We solve the peak-temperature optimization exactly for a
three-layer conductor with uniform heating in the middle layer,
prescribed minimum temperatures, wall resistances, and finite cooling
capacities. When one face alone sets the minimum feasible state and
the opposite face has additional cooling capacity, the optimal peak
first decreases and then increases with the heat input. For horizontal fluid layers, we evaluate a local Rayleigh number
on the unstably stratified part of the conductive profile. Along the
decreasing branch, it falls as the inverse fourth power of the heat input
under upper-face control and rises under lower-face control. Examples using
properties of a liquid metal battery illustrate both trends and quantify
the extra Joule heating required to lower the peak.
\end{abstract}
\maketitle
\section{Introduction}
\label{sec:introduction}

Minimum operating temperatures constrain how heat can leave an
internally heated conductor. In a layered system with two cooled faces,
the division of heat between the faces sets both the peak temperature
and the gradients within the layers. We ask how those quantities change
when the exterior exchange coefficients are chosen to minimize the peak
at each heat input.

For a three-layer conductor, if one face alone sets the minimum feasible
state and the other has additional cooling capacity, the least
admissible heating gives a higher peak than the optimum. Along the
decreasing branch, increasing the heat input cools the interior of the
heated layer and the opposite outer layer point by point. In horizontal
fluid layers, the local Rayleigh number of the unstably stratified
region changes in opposite directions under upper- and lower-face control.

Adjustable cooling makes the boundary heat flux a design variable.
Asymmetric exchange, for example, can be chosen to reduce entropy
production~\cite{Ibanez2003Asymmetric}. Temperature floors enter
insulation design and coexist with upper targets in minimax treatment
planning~\cite{Yu2016,KhalilBustany1998}. For a peak-temperature
objective~\cite{Yan2018}, the challenge is to find a tractable
formulation that retains these constraints~\cite{Angeris2021}.
Di Meglio and co-workers determine bounded cooling coefficients
numerically for transient, boundary-heated conductors~\cite{DiMeglio2024}.
The stationary layered geometry considered here permits a global
construction in terms of the two outward fluxes and a common
temperature parameter, with nonlinear residual losses and finite
cooling capacities.

Liquid metal batteries supply a physical setting in which both lower
temperature requirements and internal heating matter~\cite{Bradwell2012,KelleyWeier2018}.
The current heats mainly the resistive molten salt, coupling electrical
operation to thermal maintenance~\cite{Personnettaz2018,Guo2018ThermalManagement,Guo2021ThermalPower}.
The onset of convection in an internally heated layer depends on the
thermal boundary conditions~\cite{Goluskin2016}.
Conductive profiles and their associated convective modes have been
studied in three-layer cells~\cite{Kollner2017,Personnettaz2018}, and
thermal coupling to the surroundings affects their stability
thresholds~\cite{Hiremath2026Thermal}.
Hassaine \textit{et al.}~\cite{Hassaine2024} used temperature extrema
to identify operating regimes for given exchange conditions. Here the
exchange coefficients are design variables. We establish global optimality
under separate temperature requirements in the three layers, with wall
resistances and finite cooling capacities. The optimal profiles give
the pointwise temperature ordering and the corresponding changes in
local buoyancy forcing. Published battery transport data set the
dimensional scales of the examples.

\section{Layered conductor and cooling constraints}
\label{sec:model}

The upper layer A, middle layer E, and lower layer B have thicknesses
$H_i$ and constant thermal conductivities $\lambda_i>0$. The interfaces
are planar, the sides are adiabatic, and the only volume source is uniform
Joule heating in E. With $z$ increasing upward from the center of E,
\begin{equation}
 \lambda_i T_i''+\delta_{iE}\frac{j^2}{\sigma_E}=0,
 \label{eq:heat_equation}
\end{equation}
with temperature and heat-flux continuity at both interfaces. Here $j$
is current density, $\sigma_E$ is the electrical conductivity of E, and
$\delta_{iE}$ is one in E and zero otherwise. We neglect heating in the electrodes because their electrical
resistances are small compared with that of the electrolyte.
We use areal resistances and heat generation per horizontal area,
\begin{equation}
 R_i=H_i/\lambda_i,\qquad Q=j^2H_E/\sigma_E=u+v>0,
 \label{eq:resistances_Q}
\end{equation}
where $u,v\ge0$ are the outward fluxes through A and B. Their units are
$\mathrm{W\,m^{-2}}$; $R_i$ has units $\mathrm{m^2\,K\,W^{-1}}$.
The units of $j$, $\sigma_E$, and $\lambda_i$ are
$\mathrm{A\,m^{-2}}$, $\mathrm{S\,m^{-1}}$, and
$\mathrm{W\,m^{-1}\,K^{-1}}$, respectively. All temperatures are absolute.

A passive wall of fixed areal resistance $R_{w,i}\ge0$ separates each
outer fluid face from the environment at $T_0$. With $q_A=u$ and $q_B=v$,
\begin{align}
 \theta_i&=T_{{\rm face},i}-R_{w,i}q_i,\nonumber\\
 q_i&=r_i(\theta_i)+h_i(\theta_i-T_0),\qquad
 0\le h_i\le\bar h_i<\infty.
 \label{eq:surface_loss}
\end{align}
The selectable coefficient $h_i$ and its cap $\bar h_i$ have units
$\mathrm{W\,m^{-2}\,K^{-1}}$. The prescribed residual loss is
continuous, strictly increasing, unbounded, and zero at $T_0$.
The calculations use
\begin{equation}
 r_i(\theta)=\epsilon_i\sigma_{\rm SB}(\theta^4-T_0^4)
             +h_{0,i}(\theta-T_0),
 \label{eq:radiation}
\end{equation}
where $\sigma_{\rm SB}$ is the Stefan--Boltzmann constant,
$0<\epsilon_i\le1$, and $h_{0,i}\ge0$ is the background convection coefficient.
The total convective coefficient is $h_{0,i}+h_i$; selecting $h_i=0$
retains both radiation and any prescribed background convection.
The construction also applies to a prescribed effective linear loss
$r_i(\theta)=k_i(\theta-T_0)$ with fixed $k_i>0$. Such a law can
represent measured exterior heat loss over a specified temperature range;
its coefficient must be calibrated independently of the selectable cooling.
The numerical bounds then depend on that calibrated loss law.

The temperature in each layer must be at least its threshold $L_i>T_0$.
These may be liquidus temperatures with specified margins or higher
operating-temperature requirements. The electrode minima occur at their
outer faces; the concave electrolyte profile has its minimum at an
interface. The highest temperature lies in E under the source and flux
assumptions above.

At fixed geometry and material properties, changing the current density
varies $Q$ according to Eq.~\eqref{eq:resistances_Q}. We select $h_A$ and
$h_B$ independently at each $Q$ within their prescribed cooling caps.
Separate air or coolant flows can provide that control. We minimize
the internal peak to maximize the margin below a prescribed temperature
limit $U$. The optimal peak
$P(Q)$ determines which heat inputs meet that ceiling and, when
specified, an electrical budget.

Integration gives a common temperature parameter $K$:
\begin{align}
 \widetilde R_i&=R_i+R_E/2,\qquad S_i=\widetilde R_i+R_{w,i},\nonumber\\
 K&=T_{{\rm face},i}+\widetilde R_iq_i,
 \qquad T_{iE}=K-R_Eq_i/2,\label{eq:K_identity}\\
 T_{\rm pk}&=K-\frac{R_E}{2}\frac{uv}{u+v}.
 \label{eq:peak_identity}
\end{align}
Here $T_{iE}$ denotes the adjacent electrolyte-interface temperature and
$\theta_i=K-S_iq_i$. Extrapolating the tangent to the electrolyte
temperature profile at either interface gives $K$ at the electrolyte
midplane. The maximum lies a distance $H_Eu/Q$ below the A--E interface.

\section{Exact bounds with finite cooling capacity}
\label{sec:optimum}

\subsection{Minimum temperature parameter and flux bounds}

Define the positive fluxes $a_i,e_i$ by
\begin{equation}
 a_i=r_i(L_i-R_{w,i}a_i),\qquad
 e_i=r_i\bigl(L_E-(R_i+R_{w,i})e_i\bigr).
 \label{eq:wall_flux_floors}
\end{equation}
Each equation has a unique positive flux solution with exterior temperature
above ambient. The two roots enforce, respectively, the electrode-face
and electrolyte-interface requirements with residual losses alone.
The corresponding thresholds give
\begin{align}
 K_{i,m}&=L_i+\widetilde R_i a_i,\qquad
 K_{i,E}=L_E+R_Ee_i/2,\nonumber\\
 K_0&=\max_{i=A,B}\{K_{i,m},K_{i,E}\}.
 \label{eq:K0}
\end{align}

At fixed $K$, let $q_i^0(K)$ and $q_i^{\rm cap}(K)$ solve
\begin{align}
 q_i^0&=r_i(K-S_iq_i^0),\nonumber\\
 q_i^{\rm cap}
 &=r_i(K-S_iq_i^{\rm cap})
   +\bar h_i(K-S_iq_i^{\rm cap}-T_0).
 \label{eq:exchange_roots}
\end{align}
They are the fluxes at the lowest and highest selectable cooling.
All admissible states have $K\ge K_0$ and
\begin{align}
 q_i^0(K)&\le q_i\le\mathcal U_i(K),\nonumber\\
 \mathcal U_i(K)&=\min\left\{
 \frac{K-L_i}{\widetilde R_i},\frac{2(K-L_E)}{R_E},q_i^{\rm cap}(K)
 \right\}.
 \label{eq:flux_caps}
\end{align}
The first two upper bounds enforce the minimum temperatures at the
outer face and the adjacent electrolyte interface. The third enforces
the finite cooling capacity. These intervals are nonempty
for every $K\ge K_0$. In particular, $K_0$ remains feasible when a
cooling cap is reduced, since $h_A=h_B=0$ is still allowed.

To see why $K_0$ is necessary, first set $h_i=0$. The fluid-face and
interface temperatures then increase with $K$ and reach their prescribed
limits at the four values in Eq.~\eqref{eq:K0}. Increasing $h_i$ at
fixed $K$ increases the flux and lowers both temperatures. No state below
$K_0$ can therefore satisfy all the requirements. Conversely, the purely
residual-loss state satisfies them at $K_0$.

\subsection{Global minimum and the optimal peak at fixed heating}

Define
\begin{align}
 Q_m&=q_A^0(K_0)+q_B^0(K_0),\nonumber\\
 Q_*&=\mathcal U_A(K_0)+\mathcal U_B(K_0),\nonumber\\
 g(K)&=K-\frac{R_E}{2}
 \frac{\mathcal U_A(K)\mathcal U_B(K)}
      {\mathcal U_A(K)+\mathcal U_B(K)}.
 \label{eq:global_minimum}
\end{align}
The smallest admissible heat input is $Q_m$. We call the residual-loss
state at $Q_m$ the maintenance state. The global minimum peak is
$g(K_0)$ over all heat inputs and permitted cooling
coefficients. The minimum is attained at $Q_*$ with both fluxes at
their upper bounds.

The proof uses two monotonicities. At fixed $K$, the peak in
Eq.~\eqref{eq:peak_identity} decreases separately with $u$ and $v$,
so it is at least $g(K)$. If the residual loss is differentiable, the upper flux bound set by
$\bar h_i$ has slope
\begin{equation}
 \frac{d q_i^{\rm cap}}{dK}
 =\frac{r_i'(\theta_i)+\bar h_i}
        {1+S_i[r_i'(\theta_i)+\bar h_i]}
 <\frac1{S_i}\le\frac2{R_E}.
 \label{eq:cap_slope}
\end{equation}
Each flux bound has slope at most $2/R_E$. Where the active bounds
are differentiable, the term subtracted from $1$ in $g'$ is
at most $(\mathcal U_A^2+\mathcal U_B^2)/(\mathcal U_A+\mathcal U_B)^2$, so that
\begin{align}
 g'(K)&=1-\frac{R_E}{2}
 \frac{\mathcal U_B^2\mathcal U_A'+\mathcal U_A^2\mathcal U_B'}
      {(\mathcal U_A+\mathcal U_B)^2}\nonumber\\
 &\ge\frac{2\mathcal U_A\mathcal U_B}
          {(\mathcal U_A+\mathcal U_B)^2}>0.
 \label{eq:monotone_g}
\end{align}
For continuous, strictly increasing residual losses, the exchange law
gives $0\le S_i\,\Delta q_i^{\rm cap}\le\Delta K$ for $\Delta K>0$,
because both $\theta_i$ and $q_i^{\rm cap}$ increase with $K$.
Each $\mathcal U_i$ is therefore locally Lipschitz with slope between
$0$ and $2/R_E$. The bound on $g'$ holds almost everywhere, and integration
gives strict monotonicity through switches of the active bound.

Suppose face A controls the largest threshold in Eq.~\eqref{eq:K0}.
Its minimum flux is $c_A=\max(a_A,e_A)$; at $K_0$,
$q_A^0=\mathcal U_A=c_A$. Put
$M_A=\max(L_A+R_Ac_A,L_E)$. The complete optimal peak is
\begin{equation}
 P(Q)=
 \begin{cases}
 M_A+R_Ec_A^2/(2Q),&Q_m\le Q\le Q_*,\\
 g(K_Q),&Q\ge Q_*,
 \end{cases}
 \label{eq:optimal_curve}
\end{equation}
For $Q\ge Q_*$, $K_Q\ge K_0$ is the unique solution of
\begin{equation}
 \mathcal U_A(K_Q)+\mathcal U_B(K_Q)=Q.
 \label{eq:KQ}
\end{equation}
The B-controlled case follows by interchanging the indices.

On the first branch, $K=K_0$, $u=c_A$, and $v=Q-c_A$.
Every competing design has $u\ge c_A$ and
$T_{AE}\ge\max(L_A+R_Au,L_E)$, which bounds its peak from below
by the first line of Eq.~\eqref{eq:optimal_curve}. The constructed
fluxes attain that bound. Above $Q_*$, any feasible state must have
$K\ge K_Q$, by the upper bounds on both fluxes. Its peak
is therefore at least $g(K_Q)$, attained when both fluxes reach their
upper bounds.

$P$ decreases up to $Q_*$ and increases beyond it. Equal controlling
thresholds on opposite faces collapse the decreasing interval to a point. For strict
control by A, any positive additional capacity on B preserves a
nonempty decreasing interval; reducing that capacity can shorten it
substantially. No additional capacity on B gives $Q_*=Q_m$.

All these optima use finite coefficients. In the limit of unbounded
cooling, $q_i^{\rm cap}$ approaches $(K-T_0)/S_i$ and the wall-passivity
bound is recovered. A limiting optimum with $\theta_i=T_0$ and $q_i>0$
is then only an infimum. This distinction is absent for finite $\bar h_i$
and reappears only in the ideal limit.

\begin{figure*}[t]
 \centering
 \includegraphics[width=0.78\textwidth]{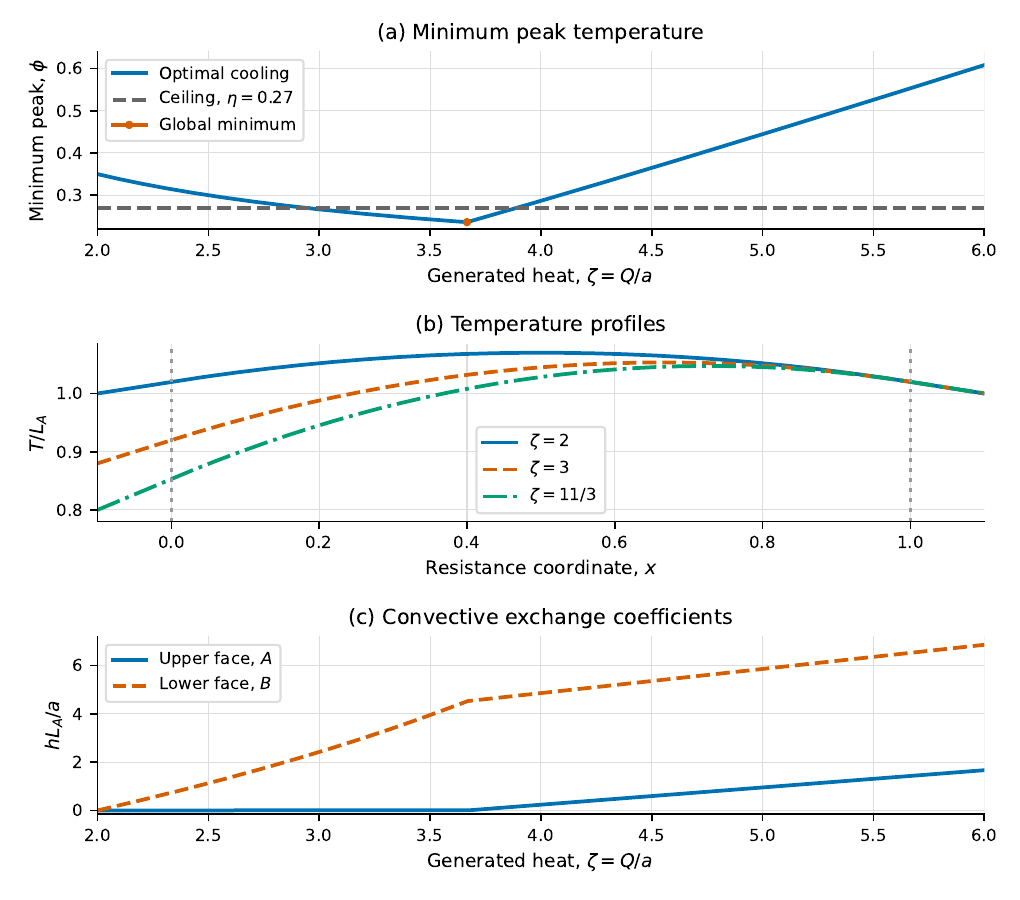}
\caption{Optimal conductive temperatures with cooling reselected at each $Q$.
The two faces have equal emissivity, with zero wall resistance and zero
background convection.
The dimensionless parameters are $r=0.1$, $\kappa=0.2$, $\ell=0.8$,
and $\tau=0.3$, as defined in Eq.~\eqref{eq:reduced_parameters}, with $L_E\le L_B$.
The equal caps $\bar h_iL_A/a=8$ are inactive over the plotted range.
(a) Minimum peak $\phi$ versus $\zeta=Q/a$, with its minimum at $11/3$.
The ceiling $\eta=0.27$ admits $2.941176\le\zeta\le3.889933$;
the lower-temperature requirements alone admit $\zeta\ge2$.
(b) Profiles at $\zeta=2$, 3, and $11/3$. The dimensionless resistance coordinate
$x=R_E^{-1}\int dz/\lambda(z)$ starts at the lower electrolyte interface;
the dotted lines mark $x=0$ and 1. As $\zeta$ increases, temperatures
fall in E and B except at the A--E interface. The profile in A is unchanged.
(c) Convective coefficients attaining the optimum; radiation persists at $h_A=0$.}
\label{fig:optimal_peak}

\end{figure*}

Figure~\ref{fig:optimal_peak} illustrates the two branches and their
profiles. The dimensionless parameters of this example are specified in
Sec.~\ref{sec:illustration}.

\section{Pointwise cooling and buoyancy forcing}
\label{sec:profile_implications}

The decrease of the optimal peak on $Q_m\le Q\le Q_*$ reflects a
pointwise ordering of the temperature fields. Suppose A alone controls
$K_0$, so that $u=c_A$ and $T_{AE}=M_A$ remain fixed. Introduce the
distance $\xi=H_E/2-z$ measured downward from the A--E interface.
The electrolyte profile and its derivative along the optimal branch are
\begin{align}
 T_E(\xi;Q)&=M_A+\frac{c_A\xi}{\lambda_E}
                  -\frac{Q\xi^2}{2\lambda_EH_E},\nonumber\\
 \left.\frac{\partial T_E}{\partial Q}\right|_{\xi}
 &=-\frac{\xi^2}{2\lambda_EH_E},\qquad 0\le\xi\le H_E.
 \label{eq:pointwise_cooling}
\end{align}
As $Q$ increases, E cools everywhere except at the fixed A--E
interface. The temperature profile in A stays fixed. In B, at
distance $s$ downward from the E--B interface,
$\partial T_B/\partial Q=-R_E/2-s/\lambda_B<0$.
When B controls, the same statement follows using the upward distance
from the E--B interface: B remains unchanged, while E and A cool.
The profiles in Fig.~\ref{fig:optimal_peak}(b) illustrate this ordering.
These comparisons hold at fixed geometry and transport properties, with
the exterior cooling reselected at each $Q$.

With both cooling coefficients fixed, $K=\theta_i+S_iq_i$ and the
boundary loss law make $q_i$ and $\theta_i$ increase with $K$,
as do $Q$ and the interface temperatures. The electrolyte
profile adds a nonnegative term proportional to $Q$ to the linear
interpolation of those temperatures. At fixed cooling, the heated
layer therefore warms point by point as $Q$ increases.

Reflecting the layer properties and boundary data about the midplane
preserves the optimal conductive peak. With gravity held fixed, the
unstably stratified region lies above the temperature maximum in either
orientation. Its depth changes as the peak moves toward the controlling
interface. Following Köllner et al.~\cite{Kollner2017}, we form a local
Rayleigh number from the depth and temperature drop of this region.
Let $g_0$ be the magnitude of gravitational acceleration and take the
thermal expansion coefficients $\beta_i$, kinematic viscosities $\nu_i$,
and thermal diffusivities $\alpha_i$ to be positive constants. The
conductive profile gives
\begin{align}
 d_u&=\frac{H_Eu}{Q},\qquad
 \Delta T_u=P-T_{AE}=\frac{R_Eu^2}{2Q},\nonumber\\
 \mathrm{Ra}_{E,u}
 &=\frac{g_0\beta_E\Delta T_u d_u^3}{\nu_E\alpha_E}
 =\frac{g_0\beta_E R_EH_E^3}{2\nu_E\alpha_E}\frac{u^5}{Q^4}.
 \label{eq:local_salt_rayleigh}
\end{align}
We use positive magnitudes for these Rayleigh measures. Their ratios
along a branch do not require numerical values of the constant buoyancy
or diffusivity coefficients. With $u_m=u(Q_m)$,
\begin{equation}
 \frac{\mathrm{Ra}_{E,u}(Q)}{\mathrm{Ra}_{E,u}(Q_m)}
 =\left(\frac{u}{u_m}\right)^5\left(\frac{Q_m}{Q}\right)^4.
 \label{eq:local_rayleigh_ratio}
\end{equation}

The two controlling faces therefore give opposite trends. Under A
control, $u=c_A$ and $\mathrm{Ra}_{E,u}\propto Q^{-4}$. Equivalently,
its ratio in Eq.~\eqref{eq:local_rayleigh_ratio} is
$[(P(Q)-M_A)/(P(Q_m)-M_A)]^4$.
Under B control, $v=c_B$, $u=Q-c_B$, and
$\mathrm{Ra}_{E,u}\propto(Q-c_B)^5/Q^4$ increases strictly, since
$d\ln\mathrm{Ra}_{E,u}/d\ln Q=(Q+4c_B)/(Q-c_B)>0$.
For the upper electrode, we use the actual temperature drop
$T_{AE}-T_{{\rm face},A}=R_Au$. When the outer face is fixed at ambient
temperature, this choice gives the magnitude used by Köllner
et al.~\cite{Kollner2017}:
\begin{equation}
 \mathrm{Ra}_A=\frac{g_0\beta_A(R_Au)H_A^3}{\nu_A\alpha_A},
 \qquad
 \frac{\mathrm{Ra}_A(Q)}{\mathrm{Ra}_A(Q_m)}=\frac{u}{u_m}.
 \label{eq:upper_electrode_rayleigh}
\end{equation}
It remains constant under A control and increases under B control.
In the latter case, both boundaries of A cool, but their temperature
difference grows. Lower temperatures throughout the heated layer
therefore need not imply smaller buoyancy measures.

The increasing-peak branch admits an exact differential criterion as
well. For $Q>Q_*$, $u=\mathcal U_A(K_Q)$ and
$Q=\mathcal U_A(K_Q)+\mathcal U_B(K_Q)$. Wherever the active bounds
are differentiable and their derivative sum is positive, differentiation gives
\begin{align}
 \frac{d\ln\mathrm{Ra}_{E,u}}{d\ln Q}
 &=5\frac{Q}{u}\frac{du}{dQ}-4,\nonumber\\
 \frac{du}{dQ}
 &=\frac{\mathcal U_A'(K_Q)}
 {\mathcal U_A'(K_Q)+\mathcal U_B'(K_Q)}.
 \label{eq:rising_branch_rayleigh}
\end{align}
At a switch, the same formulas apply on each side where the one-sided
derivatives of the bounds exist and their sum is positive. The local electrolyte
measure increases when the flux elasticity $(Q/u)\,du/dQ$ exceeds $4/5$
and decreases when it falls below $4/5$. An increasing peak temperature
alone does not determine this trend.
The upper-electrode measure follows $u(Q)$ and is nondecreasing on this
branch.

These Rayleigh measures describe the conductive stratification.
A convection threshold also depends on the varying exterior exchange
and the thermal, viscous, and thermocapillary coupling between the
layers~\cite{Kollner2017}.

\section{Finite cooling and temperature ceilings}
\label{sec:window}

\subsection{Thermal interval and ohmic budget}

A ceiling on the peak can bound the heating from below as well as
from above. Take A to control $K_0$, with the B-controlled case
obtained by interchanging the indices. The ceiling must reach the
minimum peak $g(K_0)$. For $U\ge g(K_0)$, Eq.~\eqref{eq:optimal_curve}
gives the thermal interval $Q_-\le Q\le Q_+$, with
\begin{align}
 Q_-&=\max\left\{Q_m,\frac{R_Ec_A^2}{2(U-M_A)}\right\},\nonumber\\
 g(K_U)&=U,\qquad K_U\ge K_0,\nonumber\\
 Q_+&=\mathcal U_A(K_U)+\mathcal U_B(K_U).
 \label{eq:thermal_interval}
\end{align}
Here $U\ge g(K_0)>M_A$, so the denominator is positive.
The lower endpoint exceeds $Q_m$ when the ceiling cuts the decreasing
branch. The upper endpoint lies on the increasing branch. At
$U=g(K_0)$, both endpoints equal $Q_*$ and the optimum remains attainable
with finite coefficients.

To bracket the root $K_U$, use the electrolyte-interface bounds
$\mathcal U_A+\mathcal U_B\le4(K-L_E)/R_E$. Together with
$\mathcal U_A\mathcal U_B/(\mathcal U_A+\mathcal U_B)
\le(\mathcal U_A+\mathcal U_B)/4$, this gives
\begin{equation}
 g(K)\ge\frac{K+L_E}{2},\qquad K_0\le K_U\le2U-L_E.
 \label{eq:finite_thermal_bracket}
\end{equation}
For uniform current, the electrolyte ohmic drop and heating obey
\begin{align}
 V_\Omega&=\frac{|j|H_E}{\sigma_E},\qquad Q=|j|V_\Omega,\nonumber\\
 QR_E&=\frac{\sigma_E V_\Omega^2}{\lambda_E}.
 \label{eq:voltage_heat}
\end{align}
The quadratic temperature--voltage connection is classical~\cite{Kohlrausch1900,Castellanos2003},
and its relevance to liquid metal batteries is discussed in
Ref.~\cite{Personnettaz2018}. A specified allowable electrolyte drop gives
\begin{equation}
 Q\le Q_{\rm el}=\frac{\sigma_E V_{\Omega,\max}^2}{H_E}.
 \label{eq:electrical_cap}
\end{equation}
The ohmic budget cuts the thermal interval to
$[Q_-,\min(Q_+,Q_{\rm el})]$, provided the endpoints are in order.
If $Q_{\rm el}\ge Q_m$, the lowest peak within budget occurs at
$Q=\min(Q_{\rm el},Q_*)$ and is
\begin{equation}
 P_{\rm budget}=M_A+
 \frac{R_Ec_A^2}{2\min(Q_{\rm el},Q_*)}.
 \label{eq:budget_peak}
\end{equation}
The budget can meet the ceiling if $U\ge P_{\rm budget}$. Finite
cooling coefficients attain both endpoints of a nonempty interval.
The corresponding current-density magnitudes follow from
$|j|=\sqrt{Q\sigma_E/H_E}$.

\subsection{Inverse requirement for the cooling coefficient}

One may instead prescribe $U$ and $Q_{\rm el}$ and ask how much additional
cooling capacity is necessary. The quantities $K_0$, $Q_m$, $c_A$, and
$M_A$ depend on the lower temperature requirements and residual losses.
They are independent of the selectable cooling caps. For $U>M_A$, define
\begin{equation}
 Q_{\rm need}=\max\left\{Q_m,
                  \frac{R_Ec_A^2}{2(U-M_A)}\right\}.
 \label{eq:required_heat}
\end{equation}
For comparison with arbitrarily large cooling, define
\begin{align}
 \mathcal U_i^\infty(K)
 &=\min\left\{\frac{K-L_i}{\widetilde R_i},
              \frac{2(K-L_E)}{R_E},\frac{K-T_0}{S_i}\right\},\nonumber\\
 Q_*^\infty&=\mathcal U_A^\infty(K_0)+\mathcal U_B^\infty(K_0).
 \label{eq:uncapped_flux_limits}
\end{align}
To reach the ceiling, one needs $U>M_A$ and a heating input
$Q_{\rm need}$ within both the uncapped cooling limit $Q_*^\infty$
and the electrical budget $Q_{\rm el}$. The candidate state at
that heat input is given by
\begin{align}
 u&=c_A,\qquad v_{\rm need}=Q_{\rm need}-c_A,\nonumber\\
 \theta_{B,\rm need}&=K_0-S_Bv_{\rm need}.
 \label{eq:inverse_state}
\end{align}
If $\theta_{B,\rm need}>T_0$, the exact minimum required coefficient
on B is
\begin{equation}
 h_{B,\rm req}=
 \frac{v_{\rm need}-r_B(\theta_{B,\rm need})}
      {\theta_{B,\rm need}-T_0},\qquad h_A=0.
 \label{eq:required_cooling}
\end{equation}
This coefficient is nonnegative and vanishes when $Q_{\rm need}=Q_m$.
A smaller cap on B gives $\mathcal U_B(K_0)<v_{\rm need}$, hence
$Q_*<Q_{\rm need}$ and a global minimum above $U$. This proves
necessity even if the selectable cooling on A is unrestricted.
Equation~\eqref{eq:inverse_state} proves sufficiency when
$\bar h_B\ge h_{B,\rm req}$ and $Q_{\rm el}\ge Q_{\rm need}$.
If $\theta_{B,\rm need}=T_0$ with positive flux, the requirement is
an infinite-exchange limit, and no finite cap suffices.

For the surface loss law in Eq.~\eqref{eq:radiation}, the total convective
coefficient at this minimum is $h_{0,B}+h_{B,\rm req}$.

\subsection{Dimensionless illustration}
\label{sec:illustration}

First consider no walls, no background convection, and finite caps
large enough to remain inactive on the plotted interval. Take equal
electrode resistances $R_A=R_B=R_m$, equal emissivities,
$L_A>L_B>T_0$, and $L_E\le L_B$. Let
$a=\epsilon\sigma_{\rm SB}(L_A^4-T_0^4)$ and introduce
\begin{align}
 r&=R_m/R_E,\quad \kappa=aR_E/L_A,\quad \ell=L_B/L_A,\nonumber\\
 \tau&=T_0/L_A,\quad \zeta=Q/a,\quad
 \phi=(P-L_A)/(aR_E).
 \label{eq:reduced_parameters}
\end{align}
While neither cooling cap is active, $Q_m=2a$ and the ideal profile gives
\begin{align}
 \phi(\zeta)&=
 \begin{cases}
 r+1/(2\zeta),&2\le\zeta\le\zeta_*,\\
 \zeta(rp+p^2/2),&\zeta\ge\zeta_*,
 \end{cases}\nonumber\\
 \zeta_*&=2+\frac{1-\ell}{\kappa(r+1/2)},\nonumber\\
 p&=\frac12-\frac{1-\ell}{\kappa\zeta(1+2r)}.
 \label{eq:reduced_peak}
\end{align}
The expression for $p$ applies on the second branch; on the first,
$p=u/Q=1/\zeta$. Equation~\eqref{eq:reduced_peak} applies only while
the finite cooling caps remain inactive. Appendix~\ref{app:profiles} gives the profile identities
and this limiting case.

Figure~\ref{fig:optimal_peak} uses $r=0.1$, $\kappa=0.2$,
$\ell=0.8$, $\tau=0.3$, and equal caps $\bar h_iL_A/a=8$.
Neither cap is active on the displayed range $2\le\zeta\le6$.
The minimum is at $\zeta_*=11/3$,
with $\phi=0.23636$. The illustrative ceiling
$\eta=(U-L_A)/(aR_E)=0.27$ admits
$2.941176\le\zeta\le3.889933$, throughout which these caps are inactive.

\begin{figure*}[t]
 \centering
 \includegraphics[width=0.78\textwidth]{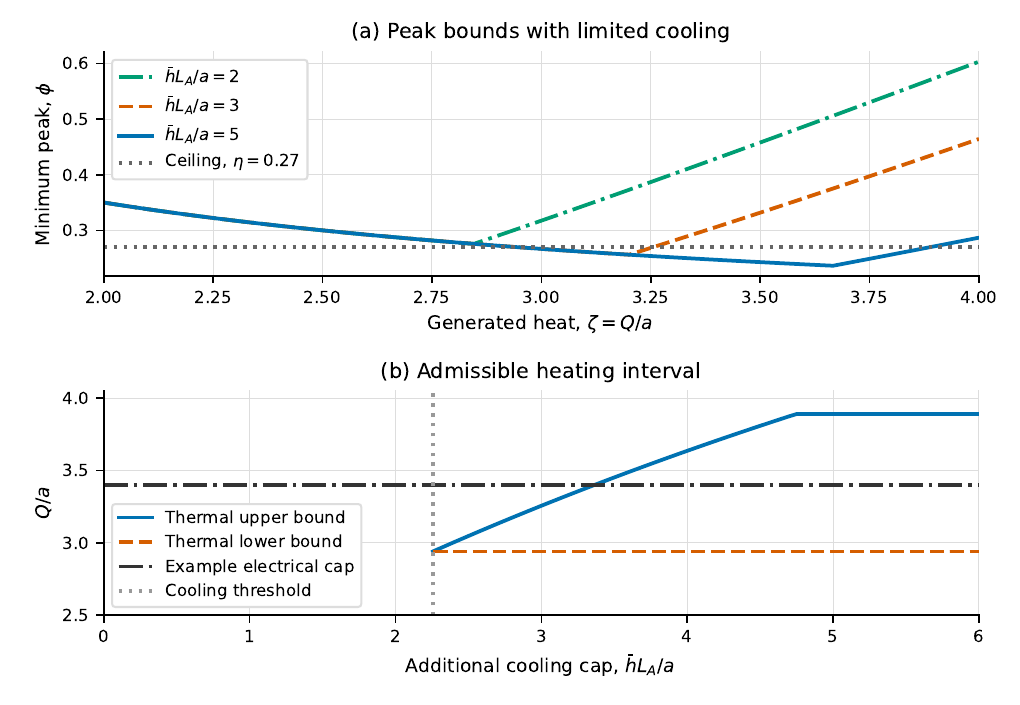}
 \caption{Finite cooling capacities and the operating interval.
The layer and radiation parameters are those of Fig.~\ref{fig:optimal_peak},
with $L_E/L_A=0.7$, zero background convection, and zero wall resistance.
Both additional cooling coefficients obey the same cap $\bar h$.
(a) Optimal peak for $\bar hL_A/a=2$, 3, and 5. The increasing branch
begins when an additional constraint becomes active; a smaller cap
can stop the decrease before both face temperatures reach their minima.
The horizontal line is the ceiling $\eta=0.27$.
(b) Exact lower and upper thermal bounds on $Q/a$ for that ceiling.
The bounds meet at $\bar h L_A/a=2.25721$ and $Q/a=2.94118$;
no admissible cooling choice exists to the left of this point.
With the illustrated electrical budget $Q_{\rm el}/a=3.4$, the allowed
heating lies above the thermal lower bound and below both upper bounds.
These are dimensionless design parameters. Cooling is chosen separately
at each heat input.}
\label{fig:bounded_cooling}

\end{figure*}

Figure~\ref{fig:bounded_cooling} adds equal finite caps with
$\bar h L_A/a=2,3,5$ and an electrical ceiling $Q_{\rm el}/a=3.4$.
Equation~\eqref{eq:required_cooling} gives
\begin{equation}
 \frac{h_{B,\rm req}L_A}{a}=2.25721,
 \qquad \frac{Q_{\rm need}}a=2.94118.
 \label{eq:example_cooling_threshold}
\end{equation}
A cap of 2 leaves the thermal ceiling out of reach even though the
electrical budget exceeds the maintenance requirement. For the cap 3, the allowed
interval is $2.94118\le\zeta\le3.25641$. The cap 5 permits the
interval $2.94118\le\zeta\le3.4$, whose upper endpoint is set by the
electrical budget. Finite cooling capacity therefore changes the
admissible operating interval without removing the decreasing branch
whenever the noncontrolling face retains positive additional capacity.

\section{Dimensional scale and the cost of reducing the peak}
\label{sec:material}

To put the temperature reduction on a dimensional scale, we use the layer
heights and transport parameters of the smaller Li$\parallel$Pb(Li) cell
modeled by Keogh \textit{et al.}~\cite{Keogh2025}, with a nominal capacity
of 241 Ah. Their electrolyte is
LiF--LiCl--LiI and the cathode lithium mole fraction is 0.25. The values
adopted from their Tables II and III are
\begin{align}
 (H_A,H_E,H_B)&=(20,10,10)\ \mathrm{mm},\nonumber\\
 (\lambda_A,\lambda_E,\lambda_B)&=(53.5,0.248,14.9)
 \ \mathrm{W\,m^{-1}\,K^{-1}},\nonumber\\
 \sigma_E&=288\ \mathrm{S\,m^{-1}}.
 \label{eq:material_parameters}
\end{align}
We use the transport coefficients tabulated at $500\,{}^\circ\mathrm C$
throughout. We set the minimum operating temperatures to
$L_A=L_E=L_B=773.15\,\mathrm K$, with $T_0=300\,\mathrm K$ and
$R_{w,A}=R_{w,B}=0$. The exterior emissivities and cooling caps are
prescribed design inputs. The choices 0.1 and 0.3 let us compare
equal emissivities with a threefold contrast in the radiative
coefficient at the surfaces $\theta_i$.

\begin{table*}[t]
\caption{Peak reduction, additional heating, and electrolyte ohmic drop
for the cell parameters in Eq.~\eqref{eq:material_parameters}.
Each face has a cooling cap of $15\,\mathrm{W\,m^{-2}\,K^{-1}}$ and
the listed background coefficient $h_0$.
Here $\Delta P=P(Q_m)-P(Q_*)$ and $\Delta Q/Q_m=Q_*/Q_m-1$.}
\label{tab:material}
\centering
\small
\setlength{\tabcolsep}{3pt}
\begin{tabular}{ccccccc}
\toprule
$\epsilon_A$ & $\epsilon_B$ &
$h_0\ (\mathrm{W\,m^{-2}\,K^{-1}})$ &
$Q_m\ (\mathrm{kW\,m^{-2}})$ & $\Delta P\ (\mathrm K)$ &
$100\Delta Q/Q_m\ (\%)$ & $V_\Omega(Q_*)\ (\mathrm V)$\\
\midrule
0.1 & 0.1 & 0 & 3.965 & 0.118 & 0.595 & 0.372\\
0.3 & 0.3 & 0 & 11.915 & 0.261 & 0.438 & 0.645\\
0.3 & 0.1 & 0 & 8.689 & 21.567 & 35.757 & 0.640\\
0.1 & 0.3 & 0 & 8.716 & 22.173 & 37.294 & 0.645\\
0.1 & 0.1 & 5 & 8.707 & 0.238 & 0.548 & 0.551
\\
\bottomrule
\end{tabular}

\end{table*}

With equal emissivities of 0.1, the peak falls by $0.118\,\mathrm K$,
from approximately $521.27$ to $521.15\,{}^\circ\mathrm C$.
Increasing both emissivities to 0.3 gives a reduction of
$0.261\,\mathrm K$ (Table~\ref{tab:material}).

The small peak reductions in the first two rows reflect the small
difference between the electrode resistances. With equal face
requirements and residual losses, zero wall resistance, and inactive
cooling caps, this difference sets the separation of the controlling
thresholds. If $R_B=R_A+\delta R$, with $\delta R>0$ small,
$a=r(L)$ and $\widetilde R=R_A+R_E/2$, expansion about equal resistances gives
\begin{equation}
 P(Q_m)-P(Q_*)=
 \frac{R_Ea\,\delta R}{8\widetilde R[1+\widetilde R r'(L)]}
 +O(\delta R^2).
 \label{eq:small_asymmetry}
\end{equation}
The peak reduction is linear in $\delta R$ to leading order.
Here $R_A/R_E=0.00927$ and $R_B/R_E=0.0166$.

\begin{figure*}[t]
 \centering
 \includegraphics[width=0.78\textwidth]{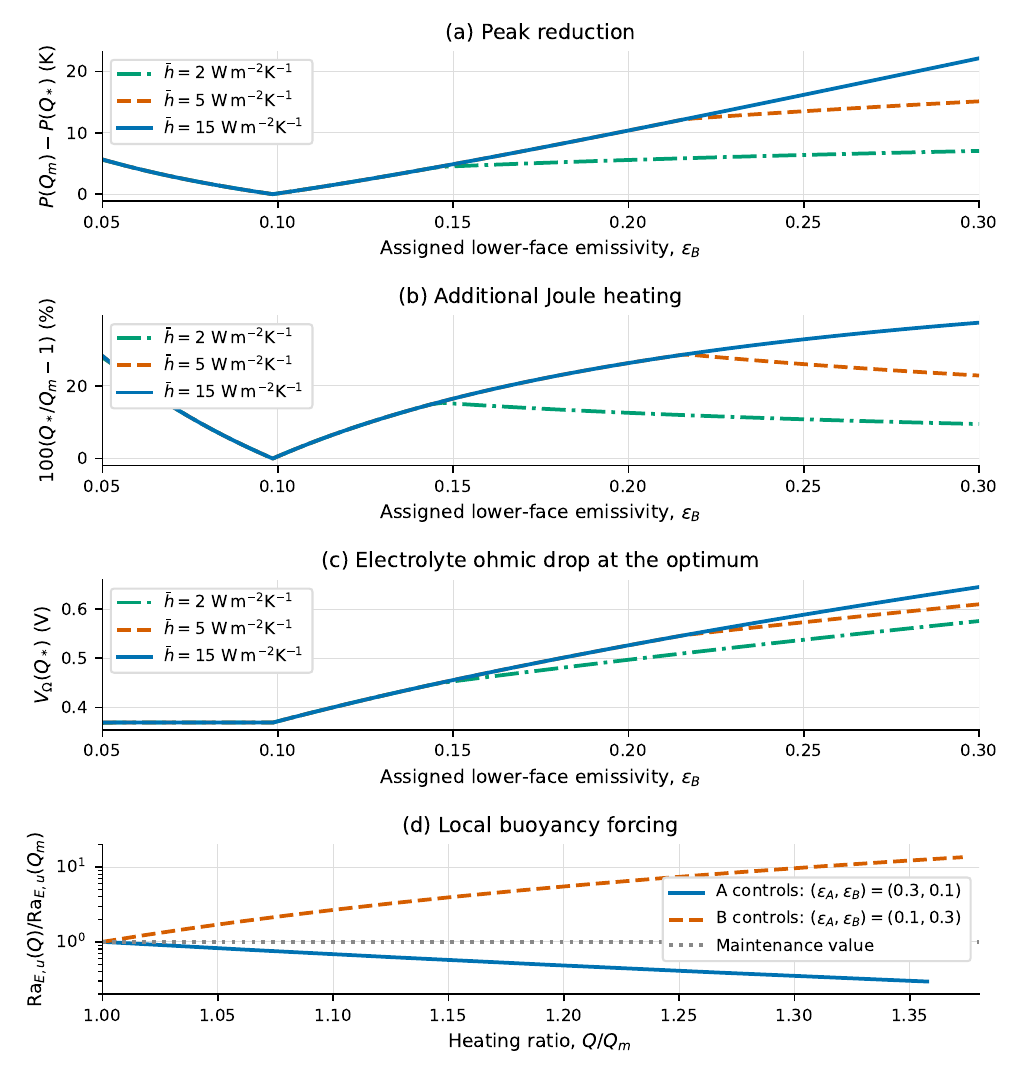}
 \caption{Effects of surface emissivity and cooling capacity for the
cell parameters in Eq.~\eqref{eq:material_parameters}.
The operating minima are $L_A=L_E=L_B=773.15\,\mathrm K$, the ambient
is $300\,\mathrm K$, and $R_{w,A}=R_{w,B}=h_{0,A}=h_{0,B}=0$.
Panels (a)--(c) vary $\epsilon_B$ at fixed $\epsilon_A=0.1$.
Each face has the same additional cooling cap,
$\bar h=2$, 5, or $15\,\mathrm{W\,m^{-2}\,K^{-1}}$.
(a) Reduction of the optimal peak between $Q_m$ and $Q_*$.
(b) Additional Joule heating needed for that reduction.
(c) Electrolyte ohmic drop at $Q_*$, using the source value
$\sigma_E=288\,\mathrm{S\,m^{-1}}$ at $773.15\,\mathrm K$.
The controlling face in panels (a)--(c) switches near
$\epsilon_B=0.09857$, where the two thresholds for $K_0$ coincide and
the decreasing branch shrinks to a point.
(d) Local electrolyte Rayleigh ratio evaluated on the conductive
profiles along the decreasing branch for the two cases in
Table~\ref{tab:buoyancy_ratios}, with
$\bar h=15\,\mathrm{W\,m^{-2}\,K^{-1}}$.
Each curve ends at its own $Q_*$ and follows Eq.~\eqref{eq:local_rayleigh_ratio}.
The vertical scale is logarithmic; the dotted line marks the value at $Q_m$.}
\label{fig:material}

\end{figure*}

For equal emissivities of 0.1 and zero background convection, B sets
$K_0$, and both outer fluid faces reach $L=773.15\,\mathrm K$ at the optimum.
Writing $a=0.1\sigma_{\rm SB}(L^4-T_0^4)=1980.1975\,\mathrm{W\,m^{-2}}$,
the fluxes are $v_*=a$ and $u_*=a\widetilde R_B/\widetilde R_A$.
The required coefficient follows directly as
$h_A^*=a(R_B-R_A)/[\widetilde R_A(L-T_0)]
=0.06059\,\mathrm{W\,m^{-2}\,K^{-1}}$, with $h_B^*=0$.
The last row of Table~\ref{tab:material} adds a background
coefficient of $5\,\mathrm{W\,m^{-2}\,K^{-1}}$ on each face.
The maintenance heat and ohmic drop increase, while the peak reduction
remains below a kelvin.

Unequal emissivities give a larger reduction. At $\epsilon_A=0.1$
and $\epsilon_B=0.3$, a cap of $15\,\mathrm{W\,m^{-2}\,K^{-1}}$
lowers the peak by about $22.2\,\mathrm K$ and raises the Joule heating
in the electrolyte by $37.3\%$. Both changes are smaller at lower
cooling caps [Fig.~\ref{fig:material}(a)--(c)].

\begin{table*}[t]
\caption{Changes between the maintenance state $Q_m$ and the
peak-minimizing state $Q_*$ for two emissivity pairs.
The geometry and thermal conductivities are those of
Eq.~\eqref{eq:material_parameters}; $L_A=L_E=L_B=773.15\,\mathrm K$,
$T_0=300\,\mathrm K$, wall resistances and background convection vanish,
and both additional cooling caps equal
$15\,\mathrm{W\,m^{-2}\,K^{-1}}$.
Here $\Delta P=P(Q_m)-P(Q_*)$,
$\rho_E=\mathrm{Ra}_{E,u}(Q_*)/\mathrm{Ra}_{E,u}(Q_m)$, and
$\rho_A=\mathrm{Ra}_A(Q_*)/\mathrm{Ra}_A(Q_m)$.}
\label{tab:buoyancy_ratios}
\centering
\begin{tabular}{cccccc}
\toprule
$(\epsilon_A,\epsilon_B)$ & Controlling face & $Q_*/Q_m$
 & $\Delta P\ (\mathrm K)$ & $\rho_E$ & $\rho_A$\\
\midrule
$(0.3,0.1)$ & A & 1.358 & 21.57 & 0.2944 & 1\\
$(0.1,0.3)$ & B & 1.373 & 22.17 & 13.58 & 2.171\\
\bottomrule
\end{tabular}
\end{table*}

The two asymmetric examples give similar peak reductions but markedly
different changes in the local buoyancy measures [Fig.~\ref{fig:material}(d)
and Table~\ref{tab:buoyancy_ratios}].
With A controlling, the electrolyte measure falls to 0.2944 of its
maintenance value and the upper-electrode measure stays fixed. With B
controlling, the same measures increase by factors of 13.58 and 2.171.
The expansion coefficients, viscosities, and diffusivities cancel
in these ratios [Eqs.~\eqref{eq:local_rayleigh_ratio} and
\eqref{eq:upper_electrode_rayleigh}].

For $\epsilon_A=0.1$ and $\epsilon_B=0.3$, the peak at $Q_m$ is
$585.61\,{}^\circ\mathrm C$, well above the $500\,{}^\circ\mathrm C$
reference for the fixed transport coefficients.

\section{Discussion and conclusion}
\label{sec:discussion}

Under lower-face control, the heated layer cools point by point
as the unstably stratified sublayer deepens and its local Rayleigh
number rises. Under upper-face control, that measure falls as
$Q^{-4}$ along the decreasing branch. The location of the controlling
face sets which gradient changes accompany the same pointwise
ordering. For Joule heating, the admissible interval also bounds the
current density and electrolyte voltage drop. The inverse bound
gives the minimum additional cooling capacity for a prescribed
ceiling and electrical budget.

The model assumes stationary conduction, constant transport properties,
adiabatic sides, and heat generation in the middle layer alone.
Quantitative predictions for a particular cell require measured exterior
exchange, temperature-dependent transport data, and phase limits at the
relevant composition and state of charge. The electrolyte may set the
controlling temperature requirement~\cite{Kim2018Electrolyte}.
Reversible and mixing heat~\cite{Personnettaz2018}, lateral losses,
wall strength, and corrosion are additional physical considerations.
Auxiliary cooling power depends on the apparatus. The optimal states
provide the base profiles and boundary data for a coupled stability
analysis.

\begin{samepage}
\begin{acknowledgments}
This line of research originated at the Laboratoire Ondes et Milieux
Complexes (LOMC), Le Havre. The author thanks Innocent Mutabazi and
Olivier Crumeyrolle for stimulating discussions on the thermal behavior
of liquid metal batteries. This work was supported in part by the Department of Energy, Office of Science, Office of Basic Energy Sciences, Award No. SC0010545.

\end{acknowledgments}
\end{samepage}

\section*{Data availability}
The analytical expressions and parameter values required to reproduce
the analytical results, the three figures, and Tables~\ref{tab:material} and~\ref{tab:buoyancy_ratios}
are provided within the article.

\section*{Conflicts of Interest}
The author declares no conflict of interest.

\appendix
\section{Profile identities and limiting case}
\label{app:profiles}

Let $x=z+H_E/2$ measure dimensional distance upward from the lower E--B interface,
so $0\le x\le H_E$. The upward conductive flux in E is
$Qx/H_E-v$. Direct integration gives
\begin{equation}
 T_E(x)=T_{BE}+\frac{vx}{\lambda_E}
                  -\frac{Qx^2}{2\lambda_EH_E}.
 \label{eq:electrolyte_profile}
\end{equation}
The electrode profiles are linear, with
$T_{AE}=T_{{\rm face},A}+R_Au$ and
$T_{BE}=T_{{\rm face},B}+R_Bv$. Evaluating
Eq.~\eqref{eq:electrolyte_profile} at $x=H_E$ yields
\begin{align}
 T_{{\rm face},A}-T_{{\rm face},B}
 &=R_Bv-R_Au+R_E(v-u)/2,\nonumber\\
 T_{{\rm face},A}+\widetilde R_Au
 &=T_{{\rm face},B}+\widetilde R_Bv=K.
 \label{eq:profile_potential}
\end{align}
The maximum is at $x=H_Ev/Q$. Consequently,
\begin{align}
 T_{\rm pk}
 &=T_{BE}+\frac{R_Ev^2}{2Q}
  =T_{AE}+\frac{R_Eu^2}{2Q},\nonumber\\
 T_{iE}&=K-R_Eq_i/2,\nonumber\\
 T_{\rm pk}&=K-\frac{R_Euv}{2Q}.
 \label{eq:profile_peak}
\end{align}
These identities are unaffected by the external wall resistance; the
walls instead enter through $\theta_i=K-S_iq_i$.

The minimum flux $c_i=\max(a_i,e_i)$ used in the main text follows
without selecting a cooling coefficient. The boundary law with $h_i\ge0$
implies $\theta_i\le r_i^{-1}(q_i)$. Therefore
\begin{align}
 T_{{\rm face},i}&\le r_i^{-1}(q_i)+R_{w,i}q_i,\nonumber\\
 T_{iE}&\le r_i^{-1}(q_i)+(R_i+R_{w,i})q_i.
 \label{eq:minimum_flux_proof}
\end{align}
Both right-hand sides increase strictly with $q_i$.
The respective requirements $T_{{\rm face},i}\ge L_i$ and
$T_{iE}\ge L_E$ thus impose $q_i\ge a_i$ and $q_i\ge e_i$.

For the no-wall, two-floor limit, write
$a=r_A(L_A)$, $b=r_B(L_B)$ and assume $L_E\le\min(L_A,L_B)$.
With arbitrarily large selectable cooling,
\begin{align}
 K_0&=\max\{L_A+\widetilde R_Aa,L_B+\widetilde R_Bb\},\nonumber\\
 u_*&=(K_0-L_A)/\widetilde R_A,\qquad
 v_*=(K_0-L_B)/\widetilde R_B.
 \label{eq:ideal_two_floor_optimum}
\end{align}
Both fluid faces are at their floors at this optimum, with finite
coefficients $(u_*-a)/(L_A-T_0)$ and $(v_*-b)/(L_B-T_0)$.
If $R_A=R_B=R_m$, the two radiative laws are identical,
$h_{0,A}=h_{0,B}=0$, and $L_A>L_B$, the maintenance state has
both faces at $L_A$, giving $Q_m=2a$. The peak-minimizing input is
\begin{equation}
 Q_*^\infty=2a+\frac{L_A-L_B}{R_m+R_E/2}.
 \label{eq:ideal_heat_optimum}
\end{equation}
Beyond this input the fixed-$Q$ optimum holds both faces at their floors:
\begin{align}
 u&=\frac{Q\widetilde R_B-(L_A-L_B)}{\widetilde R_A+\widetilde R_B},\nonumber\\
 v&=Q-u.
 \label{eq:ideal_fixed_heat_split}
\end{align}
Substitution in Eq.~\eqref{eq:profile_peak} gives
Eq.~\eqref{eq:reduced_peak}. These formulas also describe finite-cap
designs whenever the reconstructed coefficients lie below their caps,
as in the displayed range of Fig.~\ref{fig:optimal_peak}. Once a cap
binds, the general result of Sec.~\ref{sec:optimum} applies.

\section{Numerical verification and reproducibility}
\label{app:verification}

The profiles are evaluated analytically; the surface laws and optimal
heat inputs require only monotone scalar roots. A separate nonlinear
heat-balance calculation reconstructs the temperatures from the optimal
exchange coefficients, checking the two exterior laws and total heat
balance. For the bounded problem, this comparison covers 111 heat inputs
in 23 configurations, including unequal walls, a controlling electrolyte
threshold, zero additional capacity, and fixed background convection.
The largest temperature discrepancy in these tests is below
$2\times10^{-10}\,\mathrm K$.

We also minimize the peak numerically with the surface laws, phase
requirements, and cooling bounds imposed directly, starting from three
states at each heat input. We examine convergence and constraint
residuals for each candidate. Across the test set, the lowest feasible
peak agrees with the analytical optimum to within
$1.2\times10^{-5}\,\mathrm K$.
The inactive-cap limit recovers the expressions in Appendix~\ref{app:profiles}.

The conductive bounds follow from closed-form expressions and monotone
scalar equations. The analytical results and the curves in Figs.~\ref{fig:optimal_peak}--\ref{fig:material}
can be reproduced from the equations and parameter values given in the text.

\bibliography{references}

\end{document}